\documentclass[conference]{IEEEtran}
\IEEEoverridecommandlockouts

\usepackage{comment}
\usepackage{amsmath}
\usepackage{tikz}
\usepackage{xcolor}
\usepackage[margin=1in]{geometry}

\usepackage{cite}
\usepackage{amsmath,amssymb,amsfonts}
\usepackage{algorithmic}
\usepackage{graphicx}
\usepackage{textcomp}
\usepackage{xcolor}
\def\BibTeX{{\rm B\kern-.05em{\sc i\kern-.025em b}\kern-.08em
    T\kern-.1667em\lower.7ex\hbox{E}\kern-.125emX}}

\newcommand{\cS}{{\cal S}}
\newcommand{\cT}{{\cal T}}

\newcommand{\cX}{{\cal X}}

\newcommand{\abs}[1]{\left|#1\right|}

\newcommand{\mmod}{{\mbox{mod}}}

\newcommand{\field}[1]{\mathbb{#1}}

\newcommand{\F}{\field{F}}

\newcommand{\Z}{\field{Z}}

\newtheorem{theorem}{Theorem}
\newtheorem{definition}{Definition}
\newtheorem{lemma}{Lemma}
\newtheorem{proposition}{Proposition}

\begin{document}

\title{\huge{Punctured de Bruijn Arrays on the Hexagonal Grid}}

\author{\IEEEauthorblockN{Yeow Meng Chee}
\IEEEauthorblockA{Singapore University of Technology and Design\\
Singapore 487372\\
Email: ymchee@sutd.edu.sg} \and
\IEEEauthorblockN{Tuvi Etzion}
\IEEEauthorblockA{Dept. of Computer Science\\
Technion-Israel Institute of Technology\\
Haifa 3200003, Israel \\
Email: etzion@cs.technion.ac.il}}

\maketitle

\begin{abstract}
A \emph{punctured de Bruijn hexagonal torus} of radius $R$ over an
alphabet $\Sigma$ of size $q$ is a labeling of a finite hexagonal
torus $\cT$ in which every nonzero radius-$R$ window (a radius-$R$ ball) appears as the local
configuration of exactly one cell of $\cT$ (and the all-zero window does not appear at all). Such a torus has $q^{m_R}-1$
cells, where $m_R=1+3R(R+1)$ is the size of the radius-$R$ hexagonal ball.

Several direct constructions for such tori are presented.
An existence result for such tori whenever $q$ is a prime power and $q>2R$ is also proved.
When the torus has a regular hexagonal representation and $q$ is a prime power, it is proven
that for $R \geq 1$, such a torus admits a regular hexagonal representative if and only if
$q = 2$ and $R = 1$; the representative then has 127 cells.

The torus $\cT$ can be translated to a shape $\cS$ on the hexagonal grid
that tiles the infinite hexagonal grid, where the radius-$R$ neighborhoods
of the $q^{m_R}-1$ cells of any translation of $\cS$ form distinct nonzero patterns.
The constructions and existence results rely on a lattice tiling
for the shape $\cS$ and its labeling in which the labels of the cells in a radius-$R$ ball
are associated with $m_R$ linearly independent elements of $\F_{q^{m_R}}$.

Finally, we extend the construction framework to windows that
are maximal anticodes and give examples for minimum- and maximum-size maximal anticodes.
\end{abstract}


\section{Introduction}
\label{sec:PM+PR}

A de Bruijn sequence is a cyclic word over a finite alphabet in
which every block of a fixed length appears exactly once.
The sequences were called by this name based on Nicolaas Govert de Bruijn's seminal paper~\cite{deB46}.
The two-dimensional analogues were presented by Reed and Stewart~\cite{ReSt62}, who called
these arrays perfect maps. These arrays that form tori
were extensively studied over the years, e.g.~\cite{Cla86,Etz88,Etz25,Gor66,HuIs93,HuIs95,Ma84,MiPa94,Pat94}.
Related sequences are punctured de Bruijn sequences in which every nonzero block of a fixed length
appears exactly once. Of special interest is the subfamily of M-sequences, which are
punctured de Bruijn sequences generated by a linear recursion or equivalently by a primitive polynomial.
These sequences, which have great importance in theory and applications, were extensively studied
for example in the book of Golomb~\cite{Gol67}. Their two-dimensional analogues were called in~\cite{McSl76}
pseudo-random arrays. These arrays were further studied in~\cite{BCEL26,NMIF72,Spa63}.
The two types of arrays have found many applications, e.g.~\cite{DaCh14,KHYF95,LNS16,MOCDZN98,PSCF05,SPB04,SFPL10,SVPG00,SZHHDK}.
All these concepts are also summarized in~\cite{Etz24}.

Most of the literature on de Bruijn sequences and arrays focuses on
rectangular arrays and rectangular windows of the square lattice (grid) $\Z^2$.
The hexagonal lattice is, however, a natural
setting in several contexts where sixfold symmetry is intrinsic,
including crystallography, dense packings, cellular wireless
systems, and biological grid-cell models. A radius-$R$ hexagonal
neighborhood is isotropic in a way that no rectangular window can
be, which makes hexagonal de Bruijn structures attractive for
local positioning and sensing.

\begin{figure}
\vspace{-0.1cm}
\begin{picture}(90,90)(0,80)
\includegraphics[width=8cm]{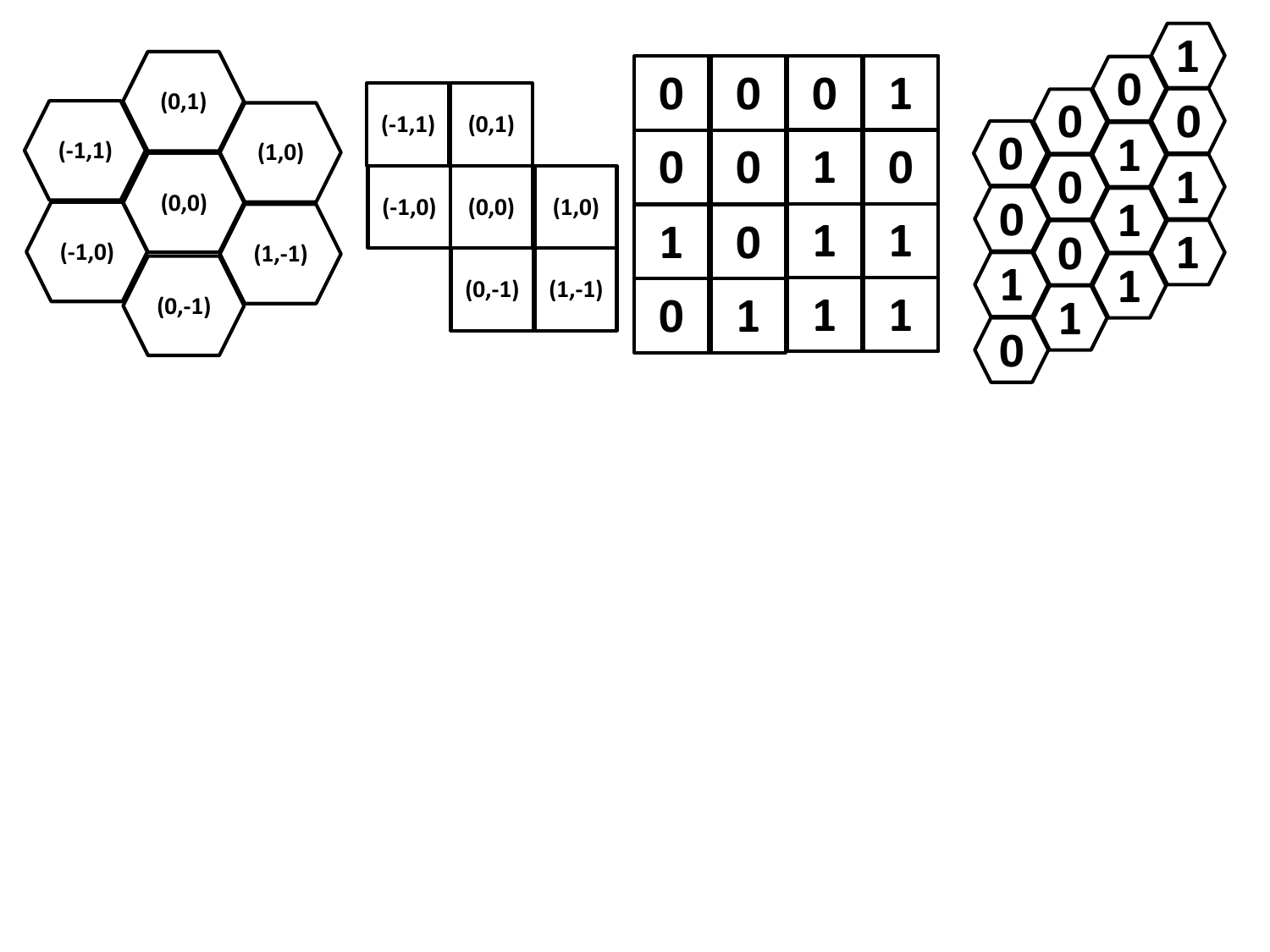}
\end{picture}
\vspace{-0.7cm}
\caption{The two drawings on the left represent translation from the hexagonal grid to the square grid.
The two drawings on the right represent the $4 \times 4$ perfect map with $2 \times 2$ window property
in the square grid and the hexagonal grid.}
\label{fig:PM}
\end{figure}

To better handle the mathematics of the hexagonal grid, we use its translation to the axial coordinates of $\Z^2$.
The six neighbors of $(a,b) \in \Z^2$ are
$$
(a \pm 1,b),  ~~ (a,b \pm 1), ~~ (a-1,b+1), ~~ (a+1,b-1)~.
$$
The (hexagonal) distance between two hexagonal cells $(a,b)$ and $(a',b')$ is the length $\ell$ of the shortest path
$$
(a,b),(a_1,b_1),(a_2,b_2),\ldots,(a_{\ell-1},b_{\ell-1}),(a',b'),
$$
where two adjacent cells in this path are neighboring cells.
An overview of the hexagonal coordinate systems can be found in~\cite{CoSl99}
and a simple demonstration is presented in Figure~\ref{fig:PM}.

A simple transformation of perfect maps and pseudo-random arrays from the square model
to the hexagonal model is to regard a rhombus with corners at $(a,b)$, $(a+\delta_1,b)$, $(a,b+\delta_2)$, $(a+\delta_1,b+\delta_2)$,
in the hexagonal grid as a rectangle with the same points on the square grid.
Therefore, it is rather simple to translate perfect maps and pseudo-random arrays from the square model to the hexagonal model.
These concepts are demonstrated in Figure~\ref{fig:PM}.
In contrast, in the current work we are concerned with windows whose shapes are hexagonal balls (and later also maximal anticodes).

A {\bf \emph{punctured de Bruijn Hexagonal torus of radius~$R$}} (in short, $R$-PDBHT) over an alphabet $\Sigma$ is
a labeling of a finite hexagonal torus in which every nonzero radius-$R$ window, over $\Sigma$, appears as the local configuration
of exactly one cell (and the all-zero window does not appear at all).

This work presents constructions, existence results, and nonexistence results for $R$-PDBHTs.
The rest of this paper is organized as follows.
In Section~\ref{sec:preli}, the background, necessary definitions, and some known results will be presented.
Our construction method for these types of arrays will be presented in Section~\ref{sec:folding}.
Basic constructions for infinite families of arrays and some examples of other arrays will be exhibited in Section~\ref{sec:basic}.
Section~\ref{sec:existence} presents the main result: an $R$-PDBHT exists whenever $q$ is a prime power and $q > 2R$.
A regular hexagonal torus with side of length $6$ and distinct nonzero radius-$1$ balls windows is presented in Section~\ref{sec:example127}.
In Section~\ref{sec:unique} it is proved that this specific example with 127 cells is the only $R$-PDBHT whose
torus admits a regular hexagon representation, over alphabets whose sizes are prime powers.
In Section~\ref{sec:anticodes} the problem is generalized and extended
to the case where the windows are maximal anticodes and in particular those of minimum size or maximum size.
Finally, the conclusion is given in Section~\ref{sec:conclusion}.

\section{Preliminaries}
\label{sec:preli}

This section is devoted to three concepts used throughout our presentation: radius-$R$ hexagonal ball,
lattice tiling, and M-sequences.

\begin{definition}
The \emph{hexagonal norm} of $(a,b) \in \Z^2$ is
$$
\|(a,b)\|_H \;=\; \max \{ |a|,|b|,|a+b| \}.
$$
The \emph{radius-$R$ hexagonal ball} (radius-$R$ hexagon) is
$$
H_R \;=\; \{(a,b)\in\mathbb{Z}^2 : \|(a,b)\|_H \le R\}.
$$
\end{definition}

Geometrically, $H_R$ is the set of lattice points inside the
regular hexagon of side length-$R$ centered at the origin.
In other words, it is the set of points whose distance from the origin is at most $R$.

\begin{lemma}
\label{lem:size}
For every integer $R\ge 0$,
$$
m_R \;:=\; |H_R| \;=\; 1+3R(R+1).
$$
\end{lemma}

\begin{figure}[ht]
\centering
\begin{tikzpicture}[line join=round,line cap=round]

\def\cellR{0.22}

\newcommand{\hexcell}[2]{%
  \pgfmathsetmacro{\cx}{1.5*\cellR*(#1)}%
  \pgfmathsetmacro{\cy}{1.7320508075688772*\cellR*((#2)+(#1)/2)}%
  \begin{scope}[shift={(\cx,\cy)}]
    \path[draw=black,line width=0.25pt,fill=blue!10]
      (0:\cellR)--(60:\cellR)--(120:\cellR)--(180:\cellR)
      --(240:\cellR)--(300:\cellR)--cycle;
  \end{scope}%
}

\def\baselineY{-1.6}

\begin{scope}[shift={(0,0)}]
\hexcell{0}{0}
\end{scope}
\node[align=center] at (0,\baselineY) {$H_0$\\$1$ cell};

\begin{scope}[shift={(1.6,0)}]
\foreach \q/\r in {0/0, 1/0, -1/0, 0/1, 0/-1, 1/-1, -1/1} {
  \hexcell{\q}{\r}
}
\end{scope}
\node[align=center] at (1.6,\baselineY) {$H_1$\\$7$ cells};

\begin{scope}[shift={(3.5,0)}]
\foreach \q in {-2,-1,0,1,2} {
  \foreach \r in {-2,-1,0,1,2} {
    \pgfmathtruncatemacro{\absq}{abs(\q)}
    \pgfmathtruncatemacro{\absr}{abs(\r)}
    \pgfmathtruncatemacro{\abssum}{abs(\q+\r)}
    \pgfmathtruncatemacro{\maxabs}{max(\absq, max(\absr, \abssum))}
    \ifnum\maxabs<3
      \hexcell{\q}{\r}
    \fi
  }
}
\end{scope}
\node[align=center] at (3.5,\baselineY) {$H_2$\\$19$ cells};

\begin{scope}[shift={(6.0,0)}]
\foreach \q in {-3,-2,-1,0,1,2,3} {
  \foreach \r in {-3,-2,-1,0,1,2,3} {
    \pgfmathtruncatemacro{\absq}{abs(\q)}
    \pgfmathtruncatemacro{\absr}{abs(\r)}
    \pgfmathtruncatemacro{\abssum}{abs(\q+\r)}
    \pgfmathtruncatemacro{\maxabs}{max(\absq, max(\absr, \abssum))}
    \ifnum\maxabs<4
      \hexcell{\q}{\r}
    \fi
  }
}
\end{scope}
\node[align=center] at (6.5,\baselineY) {$H_3$\\$37$ cells};

\end{tikzpicture}
\caption{The hexagonal balls $H_0,H_1,H_2,H_3$.
}
\label{fig:hex-balls}
\end{figure}
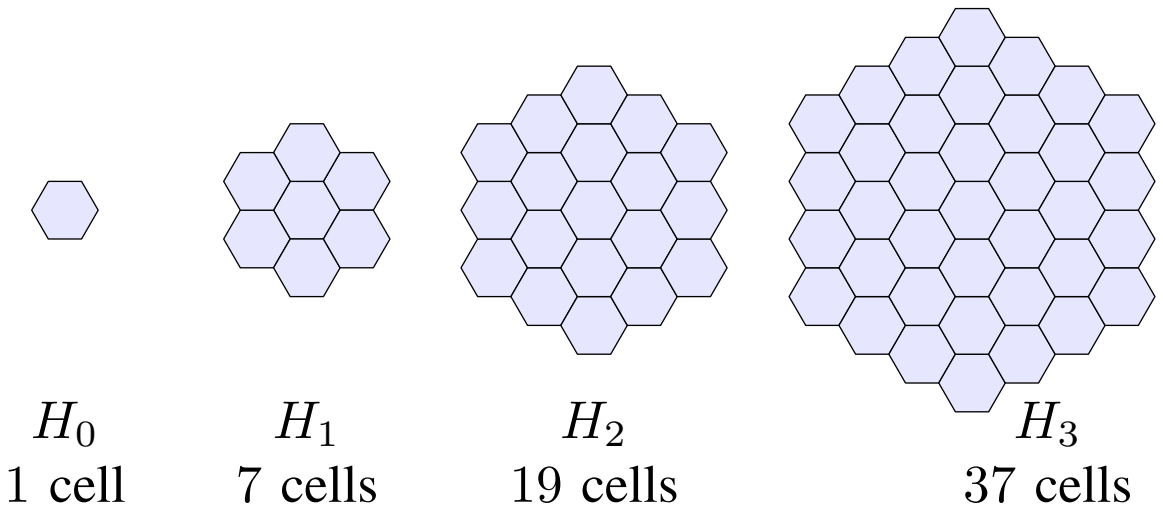

Hexagonal balls and their number of cells are depicted in Figure~\ref{fig:hex-balls}.

To form a torus from a two-dimensional shape, it is required that this shape
tiles $\Z^2$ in a periodic way.
Tiling is one of the most basic concepts in combinatorics. We say
that a discrete two-dimensional shape $\cS$ tiles the two-dimensional grid~$\Z^2$ if disjoint copies of~$\cS$ cover~$\Z^2$.
For each shape $\cS$ we define one of its points as a \emph{center}.
A \emph{tiling} of $\Z^2$ is a pair $(\Psi,\cS)$, where $\cS$ is a discrete shape and $\Psi$ is a set of points of $\Z^2$,
and copies of~$\cS$ are spread on $\Z^2$, so that the center of each copy coincides with a point of $\Psi$ and
$\cS$ tiles $\Z^2$.

One of the most common types of tiling, which is the one required
to form the torus and will be used in this work, is an \emph{integer lattice tiling}.
A two-dimensional \emph{(integer) lattice} $\Lambda$ is a discrete, additive subgroup of
$\Z^2$. W.l.o.g., we can assume that
\begin{equation}
\label{eq:lattice_def}
\Lambda = \{ u_1 v_1 + u_2v_2 ~:~ u_1,u_2 \in \Z \}~,
\end{equation}
where $v_1=(v_{1,1} , v_{1,2}),v_2=(v_{2,1} , v_{2,2})$ are two linearly independent
vectors in $\Z^2$. A lattice $\Lambda$ defined by~(\ref{eq:lattice_def})
is a sublattice of $\Z^2$. The vectors $v_1$ and $v_2$ form a \emph{basis}
for $\Lambda \subseteq \Z^2$, and the $2 \times 2$ matrix
$$
{\bf G} \triangleq
\left[\begin{array}{cccc}
v_{1,1} & v_{1,2} \\
v_{2,1} & v_{2,2}
\end{array}\right]
$$
having these vectors as its rows is called a \emph{generator matrix} for $\Lambda$.
In this case the lattice is also denoted by~$\Lambda ( {\bf G} )$.
The \emph{volume} of a lattice $\Lambda$, denoted by $V(\Lambda)$, is inversely proportional
to the number of lattice points per unit volume and hence $V(\Lambda)=\abs{ \det {\bf G} }$.


We say that $\Lambda$ is a \emph{lattice tiling} for $\cS$ if the
lattice points can be taken as the set to form a tiling
$(\Lambda,\cS)$. In this case, we have that $\abs{\cS}=V(\Lambda)$,
where $\abs{\cS}$ is the number of points in $\cS$, and we also say that $\Lambda$ tiles $\Z^2$ with $\cS$.

There is a unique tiling for a radius-$R$ hexagon.
The generator matrix for such a lattice tiling is
$$
G = \left[\begin{array}{cc}
2R+1 & -(R+1) \\
R+1 & R  \end{array}\right]
$$

There is a wide variety of literature on tiling and lattices.
We will refer the reader to two of the most interesting and
comprehensive books~\cite{CoSl99,StSz94}.


An \emph{M-sequence} $\cX=[x_0,x_1,\ldots x_{q^m-2}]$ over $\F_q$, the finite field with $q$ elements,
is a cyclic sequence generated by a linear recursion associated with a primitive polynomial $g(x)$
of degree $m$ over $\F_q$. The consecutive $m$-tuples, i.e., the windows of length $m$, of $\cX$,
are all the nonzero $m$-tuples, where each nonzero $m$-tuple, over~$\F_q$, appears exactly once
as a window in~$\cX$. It is well known that the $q^m-1$ consecutive windows of length~$m$ of $\cX$ are isomorphic
to the finite field $\F_{q^m}$ generated by a primitive element $\alpha$, a root of~$g(x)$~\cite[pp. 66--67]{Etz24}.

\section{The Projection Construction and Folding}
\label{sec:folding}

We now describe the general construction of PDBHTs from primitive elements of finite fields.
This construction is called the \emph{projection construction}, and it is a special case
of a technique called \emph{folding} which was used before for constructions of arrays
with window properties.

Let $m=m_R$ and $L\colon\F_{q^m}\to\F_q$ be any nonzero $\F_q$-linear function
and let $\alpha$ be a primitive element in $\F_{q^m}$.
For an integer~$c$, called a \emph{slope}, define
$$
\Lambda_c
=
\{(a,b) \in \Z^2:a+cb\equiv0\pmod{q^m-1}\},
$$
i.e., $\Lambda_c$ is a lattice with a generator matrix
$$
G_c = \left[\begin{array}{cc}
-c & 1 \\
q^m -1 & 0 \end{array}\right] .
$$
It can be used to tile $\Z^2$ with discrete shapes whose area is $\abs{ \det  G_c }=q^m -1$.
Let
\begin{equation}
\label{eq:projlabel}
A_c\colon\Z^2/\Lambda_c\to\F_q,
\qquad
A_c(a,b)=L\!\bigl(\alpha^{a+cb}\bigr).
\end{equation}
The lattice $\Lambda_c$ has volume $q^m-1$ in $\Z^2$ and
the labeling~\eqref{eq:projlabel} is well-defined modulo $\Lambda_c$.

\begin{definition}
\label{def:admissible}
The slope $c$ is \emph{admissible} for $(q,R,\alpha)$ if the set
$$
\mathcal{B}_c
\;=\;
\{\alpha^{a+cb}:(a,b)\in H_R\}
$$
is an $\F_q$-basis of $\F_{q^m}$.
\end{definition}

\begin{proposition}
\label{prop:projection}
The following are equivalent for the slope $c$.
\begin{enumerate}
\item[(i)] $c$ is admissible.

\item[(ii)] The labeling $A_c$ has pairwise distinct windows.

\item[(iii)] The labeling $A_c$ is an $R$-PDBHT on $\Z^2/\Lambda_c$ with $q^m-1$
cells, and every nonzero window in $\F_q^{H_R}$ occurs as the window of exactly one cell.
\end{enumerate}
\end{proposition}

This idea of projection construction is a special case of the folding idea
presented first in~\cite{McSl76} for the construction of pseudo-random arrays by
folding an M-sequence into a rectangle. The same idea was also used in~\cite{BCEL26}
to generate a larger family of such arrays and also to construct sets of arrays
with unique window property. This folding technique was generalized to apply to general shapes
admitting a lattice tiling (without requiring any window property) in~\cite{Etz11}.
The ideas in~\cite{BCEL26,McSl76} were used and proved for the binary field, while
in the current work we are concerned with any finite field. Fortunately, most of the
basic ideas which were introduced for the binary field work in all finite fields.
The only difference is that the specific constructions were proved to work in general only for
the binary field, and they need not work over arbitrary finite fields.

Let $\cS$ be a discrete shape with tiling $(\Psi,\cS)$, and let $(d_1,d_2) \in \Z^2$ be a \emph{direction}. The origin
is labeled with $0$. If the point $(a,b)$ is labeled with $j$, then the point $(a+d_1,b+d_2)$ modulo the
shape $\cS$, so that the point will be in the shape of the origin, is labeled by $j+1$ modulo $\abs{\cS}$.
The conditions for which all the points of the shape $\cS$ are labeled are given in~\cite{Etz11},
where the projection construction satisfies these conditions.

Finally, the M-sequence $\cX=[x_0,x_1,\ldots x_{q^m-2}]$ over~$\F_q$, is folded into the labeled shape $\cS$
of size $q^m-1$, where $x_i$ is assigned to the point of $\cS$ labeled with the integer $i$
(or alternatively the first digit in the $q$-ary representation of the associated element $\alpha^i$ of $\F_{q^m}$).
The theory developed in~\cite{BCEL26,Etz11} implies that if there is a patch of points in $\cS$ whose size is $\ell=m$
and labeled with the integers $i_1,i_2,\ldots,i_\ell$ such that $\alpha^{i_1}, \alpha^{i_2},\ldots,\alpha^{i_\ell}$
are linearly independent, then folding the M-sequence~$\cX$, associated with the primitive element $\alpha$, yields
a torus $\cT$ with distinct nonzero windows for this type of patch. Moreover, a necessary and sufficient condition
to determine whether the M-sequence $\cX$ yields such a torus with distinct nonzero windows for this patch is given in~\cite{BCEL26}.

\section{Basic Constructions}
\label{sec:basic}

The folding technique can be applied immediately to obtain some $1$-PDBHTs.
Let $q$ be a prime power and distinguish between $q$ congruent to $0$, $1$, and $2$
modulo~$3$. If $q \equiv k+1~(\mmod~3)$, then $v_q = q^7 -1 \equiv k ~(\mmod ~ 3)$ and we have
the following constructions for $1$-PDBHT.

\begin{theorem}
\label{thm:wide3}
For $q \equiv k+1~(\mmod~3)$ (i.e., $v_q \equiv k~(\mmod~3)~)$, where $k \in \{0,1,2\}$, form the generator matrix
$$
G_k = \left[\begin{array}{cc}
k & \frac{v_q-k}{3} \\
3 & -1  \end{array}\right]
$$
with the labeling $\ell(i,j) =i +3j~(\mmod~v_q)$ reduced to the range $\{ 0,1,\ldots,v_q-1\}$.
Folding any M-sequence of length $v_q$, over $\F_q$, into (almost) a rhombus, that tiles $\Z^2$ with $\Lambda (G_k)$,
yields a 1-PDBHT.
\end{theorem}

We continue and distinguish between the value of $q$ modulo 4.

\begin{theorem}
\label{thm:wide4}
For $q \equiv 1~(\mmod~4)$ (i.e., $v_q \equiv 0~(\mmod~4)~)$, form the generator matrix
$$
G_0 = \left[\begin{array}{cc}
0 & \frac{v_q}{4} \\
4 & -1  \end{array}\right]
$$
with the labeling $\ell(i,j) =i +4j~(\mmod~v_q)$ reduced to the range $\{ 0,1,\ldots,v_q-1\}$.
Folding any M-sequence of length $v_q$ generated by a primitive polynomial
$x^7 + a x^6 + b x +d$, where $a$, $b$, and $d$, are nonzero, over $\F_q$, into (almost) a rhombus, that tiles $\Z^2$ with $\Lambda (G_0)$, yields
a $1$-PDBHT.
\end{theorem}

Similar constructions are given when $q \not\equiv 1~(\mmod~4)$. The main disadvantage of
the constructions of Theorems~\ref{thm:wide3} and~\ref{thm:wide4} is that the width of
the rhombus is $3$ and~$4$, respectively, and as $v_q$ increases, the aspect ratio becomes increasingly unbalanced.
Using suitable primitive polynomials and their associated M-sequences, we can obtain $1$-PDBHT from
a rhombus whose width and height are about the same.

Constructing $R$-PDBHTs for $R>1$ in a similar way is more challenging.
However, we conjecture that they generally exist for every alphabet of size $q$ which is a prime power.
A binary $2$-PDBHT is constructed using the primitive polynomial
$x^{19} +  x^{17} + x^{14} + x^3+ 1$
and the lattice tiling, using direction $(1,0)$, with the generator matrix
$$
\left[\begin{array}{cc}
8 & -1 \\
7 &65535  \end{array}\right]~.
$$

A $1$-PDBHT over $\F_3$ that admits a squashed hexagonal representation with two parallel sides of length $310$
and four sides of length $3$, is obtained using a primitive element $\alpha$ which is a root of the
primitive polynomial $x^7 + 2x^6 + 2x^5 + 2x^4 +1$. The generator matrix for the lattice tiling, with direction $(1,0)$, for this hexagon is
$$
\left[\begin{array}{cc}
310 & 4 \\
314 & -3  \end{array}\right].
$$

\section{Existence of Tori When $q>2R$}
\label{sec:existence}

The constructions in Section~\ref{sec:basic} depend on the specific finite field
and more precisely on Definition~\ref{def:admissible} and Proposition~\ref{prop:projection},
or equivalently on a suitable folding. Fortunately, when $q$ is large enough, we can always
guarantee the existence of a PDBHT over $\F_q$.
Let $q > 2R$,
$$
m=m_R=1+3R(R+1),\qquad N=q^m-1,
$$
and fix a primitive element $\alpha\in\F_{q^m}$. Enumerate
$$
H_R=\{(a_i,b_i):1\le i\le m\}.
$$
For an indeterminate $t$, define the Moore determinant~\cite{Moo96}
\begin{equation}
\label{eq:MooreD}
D(t)
=
\det\left(\alpha^{a_i q^j}t^{b_i q^j}\right)_{1\le i\le m,\ 0\le j<m}
\in \F_{q^m}[t,t^{-1}].
\end{equation}
For \(t=\alpha^c\), the determinant \(D(\alpha^c)\) is exactly the
Moore determinant of the elements
\[
\alpha^{a_i+cb_i},\qquad 1\le i\le m.
\]
Therefore,
\[
D(\alpha^c)\ne0
\]
if and only if
\[
\{\alpha^{a_i+cb_i}:(a_i,b_i)\in H_R, ~ 1 \leq i \leq m \}
\]
is linearly independent over $\F_q$. Since this set has $m$~elements in the $m$-dimensional
vector space $\F_{q^m}$, this is equivalent to the admissibility of the slope $c$.



\begin{lemma}
\label{lem:moore-nonzero}
If $q\ge2R+1$, then the reduction of $D(t)$ modulo $t^N-1$ is not
zero in $\F_{q^m}[t,t^{-1}]/(t^N-1)$.
\end{lemma}

As a consequence of Lemma~\ref{lem:moore-nonzero}, some nonzero element $t\in\F_{q^m}$ is not a root of
that reduced polynomial and because $\alpha$ is primitive, this element
has the form $t=\alpha^c$. The corresponding slope $c$ is admissible.

\begin{theorem}
If $R \geq 1$ and $q$ is a prime power satisfying $q > 2R$, then there exists a $q$-ary $R$-PDBHT.
\end{theorem}

\section{A Regular Hexagon With $127$ Cells}
\label{sec:example127}

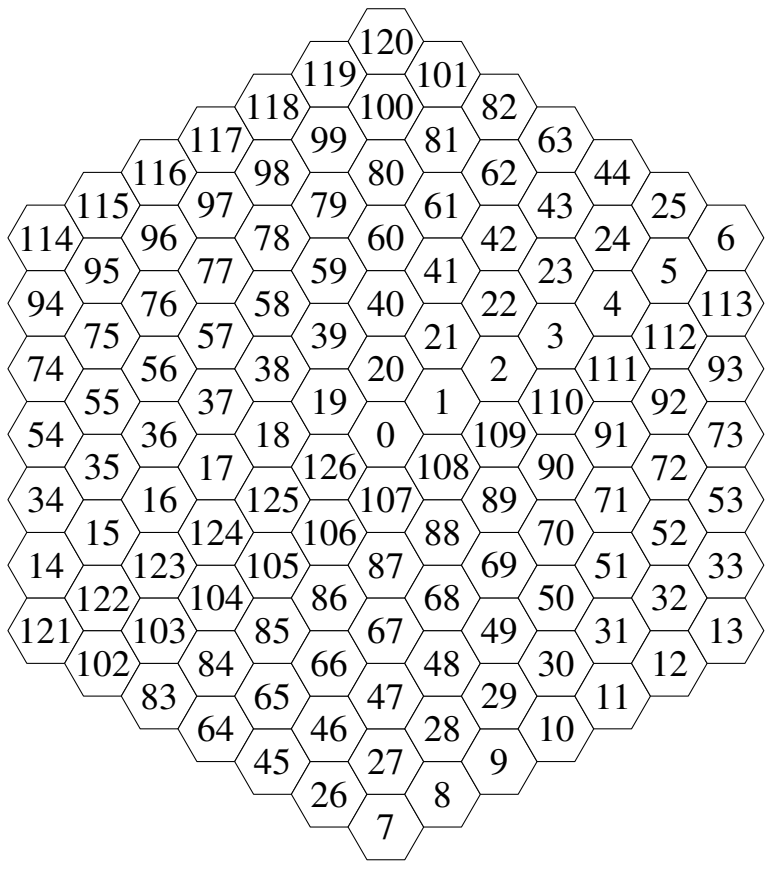
\begin{figure}[h]
\centering
\begin{tikzpicture}[line join=round,line cap=round]

\def\cellR{0.25}

\newcommand{\hexlabel}[3]{%
  \pgfmathsetmacro{\cx}{1.5*\cellR*(#1)}%
  \pgfmathsetmacro{\cy}{1.7320508075688772*\cellR*((#2)+(#1)/2)}%
  \begin{scope}[shift={(\cx,\cy)}]
    \path[draw=black,line width=0.20pt,fill=white]
      (0:\cellR)--(60:\cellR)--(120:\cellR)--(180:\cellR)
      --(240:\cellR)--(300:\cellR)--cycle;
    \node[font=\scriptsize] at (0,0) {#3};
  \end{scope}%
}

\foreach \qq/\rr/\lab in {
-6/0/121,-6/1/14,-6/2/34,-6/3/54,-6/4/74,-6/5/94,-6/6/114,
-5/-1/102,-5/0/122,-5/1/15,-5/2/35,-5/3/55,-5/4/75,-5/5/95,-5/6/115,
-4/-2/83,-4/-1/103,-4/0/123,-4/1/16,-4/2/36,-4/3/56,-4/4/76,-4/5/96,-4/6/116,
-3/-3/64,-3/-2/84,-3/-1/104,-3/0/124,-3/1/17,-3/2/37,-3/3/57,-3/4/77,-3/5/97,-3/6/117,
-2/-4/45,-2/-3/65,-2/-2/85,-2/-1/105,-2/0/125,-2/1/18,-2/2/38,-2/3/58,-2/4/78,-2/5/98,-2/6/118,
-1/-5/26,-1/-4/46,-1/-3/66,-1/-2/86,-1/-1/106,-1/0/126,-1/1/19,-1/2/39,-1/3/59,-1/4/79,-1/5/99,-1/6/119,
0/-6/7,0/-5/27,0/-4/47,0/-3/67,0/-2/87,0/-1/107,0/0/0,0/1/20,0/2/40,0/3/60,0/4/80,0/5/100,0/6/120,
1/-6/8,1/-5/28,1/-4/48,1/-3/68,1/-2/88,1/-1/108,1/0/1,1/1/21,1/2/41,1/3/61,1/4/81,1/5/101,
2/-6/9,2/-5/29,2/-4/49,2/-3/69,2/-2/89,2/-1/109,2/0/2,2/1/22,2/2/42,2/3/62,2/4/82,
3/-6/10,3/-5/30,3/-4/50,3/-3/70,3/-2/90,3/-1/110,3/0/3,3/1/23,3/2/43,3/3/63,
4/-6/11,4/-5/31,4/-4/51,4/-3/71,4/-2/91,4/-1/111,4/0/4,4/1/24,4/2/44,
5/-6/12,5/-5/32,5/-4/52,5/-3/72,5/-2/92,5/-1/112,5/0/5,5/1/25,
6/-6/13,6/-5/33,6/-4/53,6/-3/73,6/-2/93,6/-1/113,6/0/6
}{
  \hexlabel{\qq}{\rr}{\lab}
}

\node[anchor=west] at (-2.8,-3.8)
{};

\end{tikzpicture}
\vspace{-1.25cm}
\caption{The regular $127$-cell representative $H_6$ with its labeling.}
\label{fig:projection-indices}
\end{figure}

In all the constructions and the examples given so far, the hexagonal tori
were not represented by regular hexagons. In this section such an example is presented.
Consider the tiling of the radius-$6$ hexagon with the lattice whose generator matrix is
$$
G = \left[\begin{array}{cc}
13 & -7 \\
7 & 6  \end{array}\right]
$$
and its labeling presented in Figure~\ref{fig:projection-indices}.

Consider now the M-sequence $\cX$ generated by the polynomial $x^7 + x+1$.
When $\cX$ is folded using this labeling a $1$-PDBHT that admits
a regular hexagonal representative with side of length $6$, is obtained.

\section{A Uniqueness Theorem}
\label{sec:unique}

Are there other $R$-PDBHTs with different parameters, alphabet $q$, and side of length $K$, that admits a regular hexagonal representative
like the one in Section~\ref{sec:example127}.

\begin{proposition}
\label{prop:reduce}
Suppose an $R$-PDBHT over a
prime-power alphabet $q=p^s$ admits a regular representation with
side of length $K$. Then $p=2$, and the integers
$$
x=2K+1,\qquad n=s\,m_R+2
$$
satisfy
\begin{equation}
\label{eq:diophantine}
3x^2+5=2^n.
\end{equation}
\end{proposition}

\begin{theorem}[page 478 in\cite{LeSo20}]
\label{thm:3x2plus5}
The positive integer solutions of
$$
3x^2+5=2^n
$$
are exactly
$$
(x,n)=(1,3),\ (3,5),\ (13,9).
$$
\end{theorem}

\begin{theorem}
\label{thm:main}
For $R,K \geq 1$ and a prime power $q$, there exists a $q$-ary $R$-PDBHT with a regular hexagonal fundamental domain $H_K$
if and only if $(q,R,K)=(2,1,6)$.
\end{theorem}
\begin{IEEEproof}
Suppose such a representative exists for radius $R$, alphabet
size $q=p^s$, and side length-$K$. By Proposition
\ref{prop:reduce} we have $p=2$, and the integers $x=2K+1$,
$n=sm_R+2$ satisfy $3x^2+5=2^n$. By Theorem
\ref{thm:3x2plus5}, exactly one of the following holds.

\begin{enumerate}
\item $(x,n)=(1,3)$ implies $K=0$, the trivial radius-$0$.

\item $(x,n)=(3,5)$ implies $sm_R=n-2=3$. But $m_R=1+3R(R+1)\ge 7$ for every $R\ge 1$,
contradiction.

\item $(x,n)=(13,9)$ implies
the only nontrivial possibility, binary radius-$1$
torus on $127$ cells.
\end{enumerate}
\end{IEEEproof}

\section{Constructions with Maximal Anticodes}
\label{sec:anticodes}

\begin{figure}
\vspace{-0.1cm}
\begin{picture}(90,90)(0,80)
\includegraphics[width=8cm]{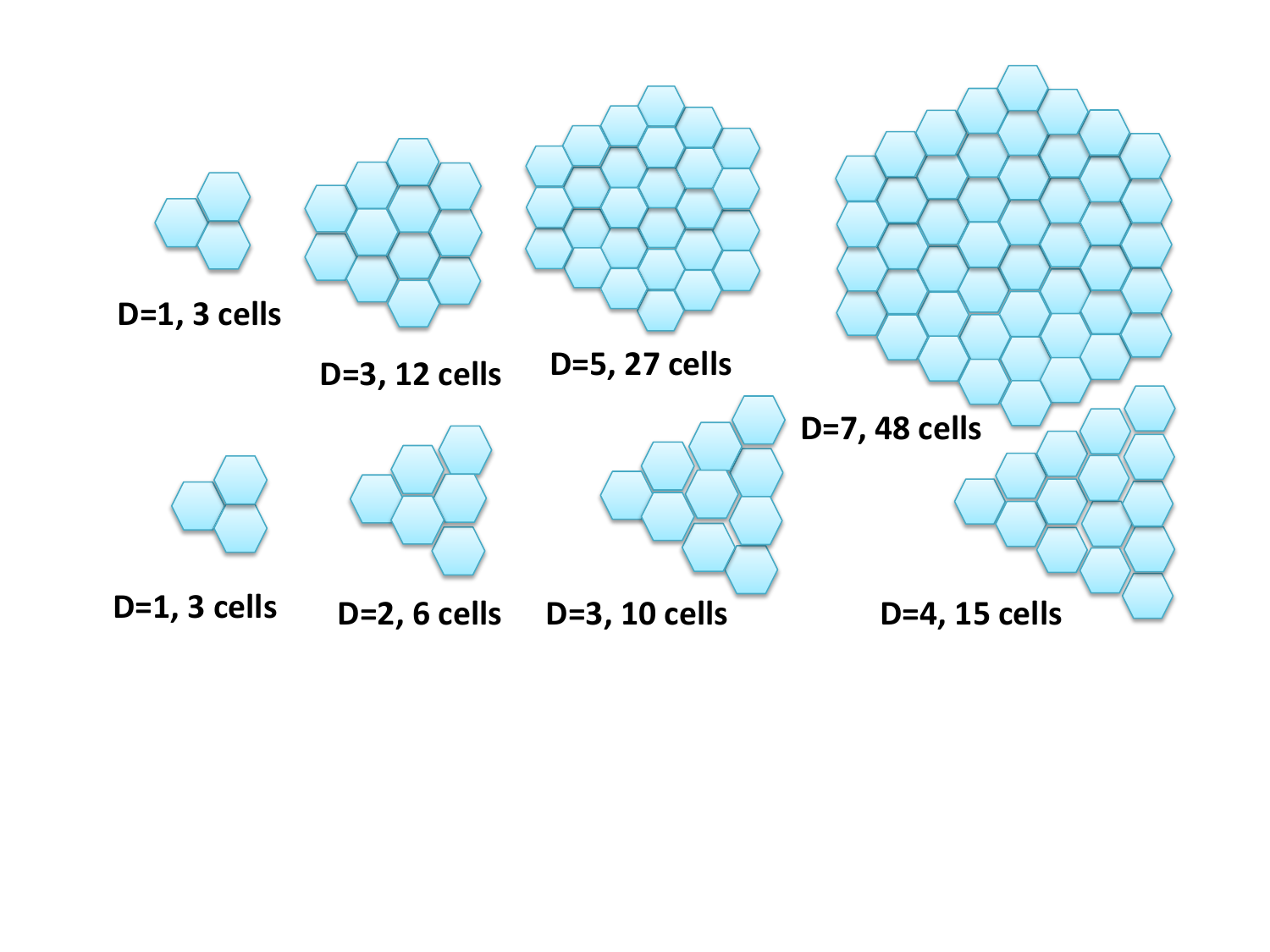}
\end{picture}
\vspace{0.7cm}
\caption{Maximal anticodes with diameter ${\bf D}$; the four on the top are of maximum size; the four at the bottom are of minimum size.}
\label{fig:anticodes}
\end{figure}

The radius-$R$ hexagonal ball is an anticode with diameter $D=2R$, where
an anticode of diameter $D$ is a shape in which the maximum hexagonal distance between any two cells
is $D$. In~\cite{BEMP10} it was shown that there are exactly $\big\lceil \frac{D+1}{2} \big\rceil$ distinct
maximal anticodes in the hexagonal model. Such anticodes have nice properties, e.g., the perimeter of a maximal
anticode with diameter $D$ is $3D$. The smallest maximal anticode with diameter $D$ is a triangle with a base that contains $D+1$ cells
and the total number of its cells is $\frac{(D+1)(D+2)}{2}$. The maximum size anticode with even diameter $D$ is a ball with radius $R=D/2$
and hence its size is $3 \frac{D}{2} ( \frac{D}{2} +1)+1$. An anticode of maximum size with odd diameter $D$ has size $3 \left( \frac{D+1}{2} \right)^2$.
There are more properties for these anticodes that will be explored in another work.
Especially, some are equivalent to other structures; see sequences A028896, A077043, A211441, and A100536 in~\cite{Slo03}.
A few such anticodes with their number of cells are depicted in Figure~\ref{fig:anticodes}.

The definition of $R$-PDBHT is extended to a {\bf \emph{punctured de Bruijn hexagonal anticode tori with diameter~$D$}}
(in short, $D$-PDBHAT). Except for the radius-$R$ hexagonal ball, which is a diameter-$(2R)$ hexagonal maximum size anticode,
the only other anticodes that can tile $\Z^2$ are those of maximum size. The generator matrix for a lattice tiling of such an anticode
with odd diameter $D$ is
$$
G = \left[\begin{array}{cc}
(D+1)/2 & (D+1)/2 \\
-(D+1)/2 & D+1  \end{array}\right] .
$$
This lattice tiling is appropriate for the two possible orientations (depending on its side length) of the anticode.

\begin{figure}
\vspace{-0.1cm}
\begin{picture}(90,90)(0,80)
\includegraphics[width=8cm]{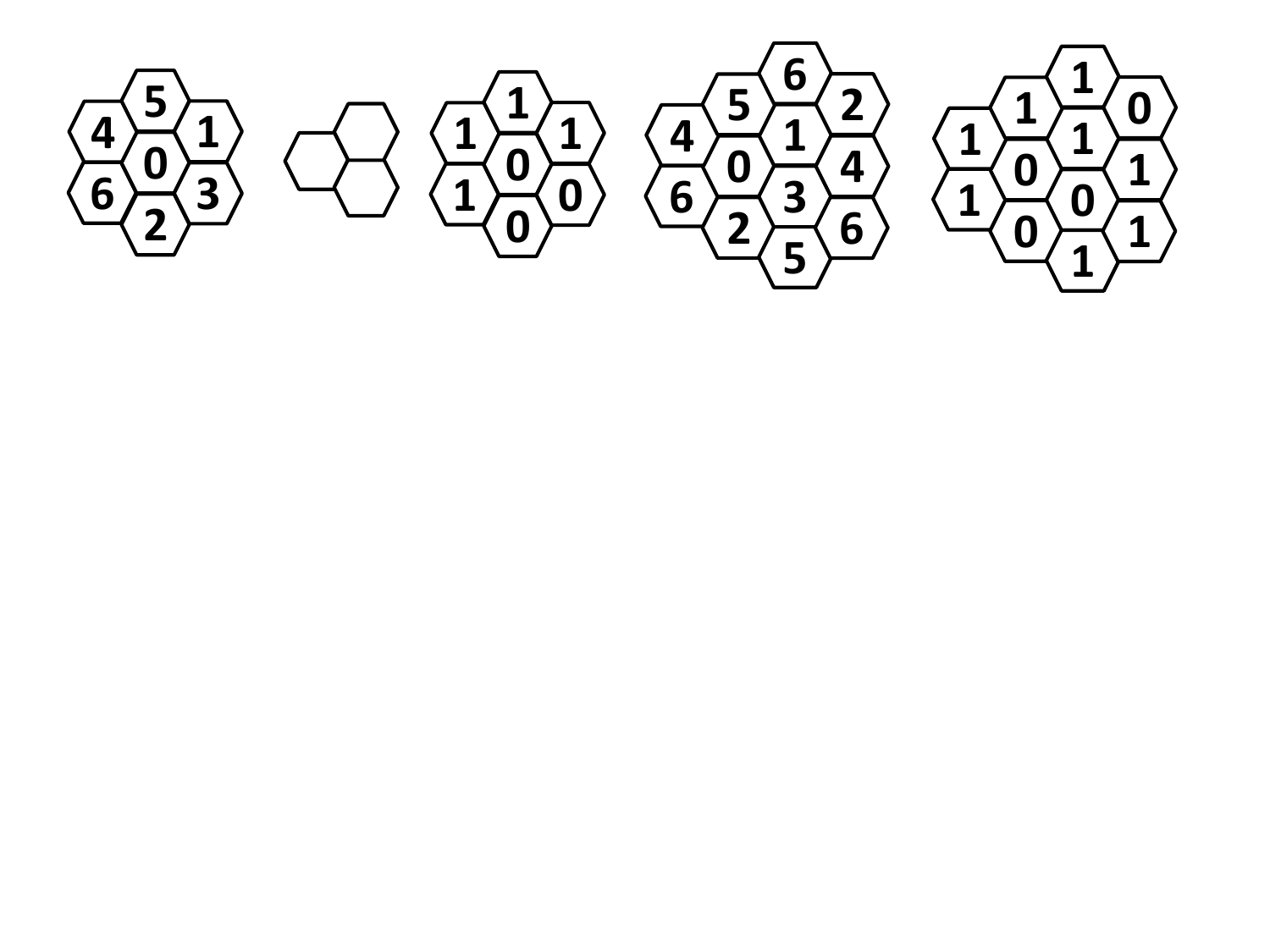}
\end{picture}
\vspace{-1.3cm}
\caption{$1$-PDBHAT that admits regular hexagonal representative (with $H_1$) for the shown anticode,
where the M-sequence $[0100111]$ is folded into the radius-$1$ hexagonal ball.
The labeling is given, and it is extended (as in the hexagonal grid) to see all the $7$ neighborhoods.}
\label{fig:simpleHex}
\end{figure}

A very simple $1$-PDBHAT that admits a radius-$1$ hexagonal representative is depicted in Figure~\ref{fig:simpleHex}.
The M-sequence $[0100111]$ is used for this $1$-PDBHAT.

Another example, a $2$-PDBHAT admitting a $7 \times 9$ rhombic representative, is constructed
using a lattice with the generator matrix
$$
\left[\begin{array}{cc}
0 & 7 \\
9 & -1  \end{array}\right],
$$
folding in the direction $(1,0)$, and a primitive element $\alpha$ satisfying $\alpha^6 = \alpha^5 +1$
that generates $\F_{64}$. The anticode with diameter $2$ is the maximal anticode of minimum size, i.e., the triangle
depicted in Figure~\ref{fig:anticodes}. It has two possible orientations, and both can be used in this example.
This is in contrast to the example in Figure~\ref{fig:simpleHex}, where only one orientation can be used.

%

\section{Conclusion and Future Work}
\label{sec:conclusion}

The concept of de Bruijn hexagonal torus was introduced and several constructions of such tori were presented.
An existence theorem for $q$-ary radius-$R$ punctured de Bruijn tori for each prime power $q$
and radius $R$, such that $q > 2R$, was proved. It is proven that there is a unique
$q$-ary radius-$R$ punctured de Bruijn regular hexagonal torus. This torus exists only for
$q=2$ and $R=1$, and has $127$ cells. The results were extended to maximal anticodes in the hexagonal grid.

The exposition in the paper leads to many interesting problems for future research. These problems
as well as more properties and complete proofs of the results, not given for lack of space, will be presented
in the full version of this work. One concrete open question is whether an $R$-PDBHT exists fr every prime power $q \leq 2R$ and $R \geq 2$
when the period region is unrestricted.

\begin{center}
{\bf AI Declaration}
\end{center}
The problem was initiated by one of the authors (and it was not been considered before) who later used ChatGPT to ask for
solutions. The main method used by ChatGPT  to solve was introduced to the second author who immediately saw that it can be described
in a simpler way with methods he used in the past. The sections that ChatGPT was involved ar V, VI, and VII.
ChatGPT was also used for a critical review of the paper.
Some of his suggesteion for editing and additional reference were adopted.

%

\end{document}